\documentclass[10pt,aps,prl,twocolumn,superscriptaddress,numerical]{revtex4-2}
\usepackage[left=1.in, right=1in, top=1in, bottom=1in]{geometry}
\usepackage[utf8]{inputenc}
\usepackage[T1]{fontenc}
\usepackage[pdftex]{graphicx}
\usepackage[usenames,dvipsnames,svgnames]{xcolor}
\usepackage{amsmath}
\usepackage{amsfonts}
\usepackage{amssymb,comment}
\usepackage{physics}
\usepackage{braket}
\usepackage{dsfont}
\usepackage{bbold}
\usepackage{comment}
\usepackage[colorlinks,bookmarks=false,citecolor=NavyBlue,linkcolor=Red,urlcolor=blue]{hyperref}
\usepackage{tikz}
\usetikzlibrary{arrows.meta,calc,positioning}
\usepackage{orcidlink}
\usetikzlibrary{patterns,decorations.pathreplacing,calligraphy}
\usetikzlibrary{shapes,arrows.meta,decorations.pathmorphing}

\definecolor{eblue}{RGB}{140,140,255}
\definecolor{spink}{RGB}{255,182,193}
\newcommand{\cblock}[3]{\tikz[baseline=-0.6ex]{\fill[#1] (0,-0.22) rectangle (#2,0.22); \node[inner sep=0pt] at (#2/2,0) {$#3$};}}
\newcommand{\eee}{\cblock{eblue}{0.6}{e}}
\newcommand{\sss}{\cblock{spink}{0.6}{s}}
\newcommand{\sej}{\tikz[baseline=-0.6ex]{\fill[spink] (0,-0.22) rectangle (0.4,0.22); \fill[eblue] (0.4,-0.22) rectangle (0.8,0.22);
  \node[inner sep=0pt] at (0.2,0) {$s$}; \node[inner sep=0pt] at (0.6,0) {$e$};
  \node[font=\tiny,anchor=south,inner sep=1pt] at (0.4,-0.45) {$j$};}}
\newcommand{\Clifford}{{\text{Cl}}}  

\newcommand{\Wg}{{\text{Wg}}} 

\newcommand{\Id}{\mathbb{1}}

\newcommand{\Ex}{\mathbb{E}} 

\newcommand{\Pur}{\text{Pur}}

\definecolor{mycolor1}{rgb}{0.82,0.82,1.}
\definecolor{mycolor2}{rgb}{0.62,0.62,1.}
\definecolor{mycolorbd}{rgb}{0.0,0.0,1.}
\tikzset{cross/.style={cross out, draw, 
         minimum size=2*(#1-\pgflinewidth), 
         inner sep=0pt, outer sep=0pt}}

\usetikzlibrary{decorations.pathreplacing,decorations.pathmorphing,arrows.meta}
\definecolor{photon}{RGB}{200,60,30}

\newcommand{\llangle}{\langle\!\langle}
\newcommand{\rrangle}{\rangle\!\rangle}

\begin{document}

\title{Error correction from sequentially emitted random matrix product codes}
\author{Luca Lumia~\orcidlink{0000-0002-5441-2604}}
\affiliation{University of Strasbourg and CNRS, CESQ and ISIS (UMR 7006), aQCess, 67000 Strasbourg, France}

\author{Arman Sauliere~\orcidlink{0000-0002-1778-7263}}
\affiliation{Laboratoire de Physique Th\'eorique et Mod\'elisation, CNRS UMR 8089, CY Cergy Paris Universit\'e, 95302 Cergy-Pontoise Cedex, France}
\affiliation{JEIP, UAR 3573 CNRS, Collège de France, PSL Research University,
11 Place Marcelin Berthelot, 75321 Paris Cedex 05, France}

\author{Guido Pupillo~\orcidlink{0000-0002-1549-0386 }}
\affiliation{University of Strasbourg and CNRS, CESQ and ISIS (UMR 7006), aQCess, 67000 Strasbourg, France}

\author{Jacopo De Nardis~\orcidlink{0000-0001-7877-0329}}
\affiliation{Laboratoire de Physique Th\'eorique et Mod\'elisation, CNRS UMR 8089, CY Cergy Paris Universit\'e, 95302 Cergy-Pontoise Cedex, France}
\affiliation{JEIP, UAR 3573 CNRS, Collège de France, PSL Research University,
11 Place Marcelin Berthelot, 75321 Paris Cedex 05, France}

\author{Guglielmo Lami~\orcidlink{0000-0002-1778-7263}}
\affiliation{Laboratoire de Physique Th\'eorique et Mod\'elisation, CNRS UMR 8089, CY Cergy Paris Universit\'e, 95302 Cergy-Pontoise Cedex, France}
\affiliation{JEIP, UAR 3573 CNRS, Collège de France, PSL Research University,
11 Place Marcelin Berthelot, 75321 Paris Cedex 05, France}

\begin{abstract}
We study the protection of quantum information encoded into matrix product states (MPS), as generated by sequential photon emission from a register of quantum emitters. Alternating random unitaries on the emitter register with emissions, the protocol encodes $k$ logical qubits into an entangled MPS of $n$ photons, with bond dimension set by the total number of emitters. We characterize the robustness of this encoding against heralded qubit loss, the dominant error in photonic communication, combining efficient stabilizer simulations and decoding of Clifford encoders, with an analytical statistical-mechanics description, which maps the problem onto a chain of domain walls and reproduces quantitatively the results. Despite the limitations imposed by sequential emission, a protected phase extends up to the quantum capacity threshold. While a subextensive but finite information residual prevents perfect recovery at finite size, the deficit can be suppressed exponentially with the number of auxiliary emitters, allowing asymptotically reliable transmission. 
\end{abstract}
\maketitle


The reliable transmission of quantum states is a fundamental task in quantum communication, with applications ranging from teleportation and quantum key distribution to quantum networking and distributed computing~\cite{Wilde_2016, Bennett_1993, Caleffi_2024, Wehner_2018, Barnum_1998, Schumacher_1997}. Photons are natural carriers of information, with qubits encoded in optical degrees of freedom such as polarization or time bins, and transmitted through fibers or free-space~\cite{Azuma_2023, Lindner_2009, Schon_2005, Schon_2007}. Light--matter interfaces connect these channels to stationary qubits, 
with primitives including photon emission, atom--photon entanglement and reversible state transfer, and emitter registers with multiple addressable qubits experimentally demostrated across several platforms~\cite{Hammerer_2010, Lodhal_2015, Brendel_1999, Kuhn_2002, Boozer_2007, Wilk_2007, Ritter_2012, Thomas_2022, Wenniger_2024, Hartung_2024}.

\vspace{-0.2mm}
Photon losses suppressing the signal remain a major limitation, whose solutions mainly include quantum repeaters, and the use of target photonic cluster states or loss-tolerant encodings~\cite{Briegel_1998,Azuma_2015,Varnava_2006,Borregaard_2020,Grassl_1997,Khesin_2025}. However, preparing these resources can be demanding, because engineering photon--photon entanglement requires probabilistic operations, limited by a post-selection barrier, or sequential emission protocols, which are deterministic, but preparing specific targets often requires highly complex circuits~\cite{Buterakos_2017, Hilaire_2021, Li_2022, Zhan_2023, Takou_2025, Revis_2026}. 

\vspace{-0.2mm}
This raises the question of how much protection sequential emission provides by itself. We store the logical qubits in the emitter register, and alternate random unitaries with photon emission. Rather than optimizing for a target state, randomization captures the generic properties of sequential emission, generating entangled photons in a matrix product state (MPS)~\cite{Schon_2005,Schon_2007}. The logical information spreads along the photonic stream, reducing its vulnerability to individual photon errors and motivating the study of its intrinsic protection.

In this work we quantify this protection against heralded photon losses through the coherent information, which we compute with efficient simulations of the full encoding-decoding protocol for random Clifford encoders, and describe analytically with a statistical-mechanics model. We show that these encoders achieve the capacity of the erasure channel at any finite rate, and that the residual error after decoding decays exponentially with the number of auxiliary emitters. Sequential emission thus provides near-optimal asymptotic protection against photon loss, requiring a small emitter overhead beyond those storing the logical qubits.

\begin{figure*}[t]
\centering


\begin{minipage}[c]{0.41\textwidth}
\centering
\raisebox{-0.1cm}[0.2pt][0pt]{%
\resizebox{\linewidth}{!}{%
\begin{tikzpicture}[
    baseline=(current bounding box.center),
    scale=0.72,
    photonleg/.style={
        photon,thick,decorate,
        decoration={
            snake,
            amplitude=1.3pt,
            segment length=4.5pt,
            post length=2pt
        },
        -{Stealth[length=4pt]}
    }
]


\pgfmathsetmacro{\dv}{0.25}
\pgfmathsetmacro{\gap}{0.12}
\pgfmathsetmacro{\yq}{-\dv-\gap}

\pgfmathsetmacro{\xq}{7.30}
\pgfmathsetmacro{\xkone}{7.58}
\pgfmathsetmacro{\xktwo}{7.86}
\pgfmathsetmacro{\W}{8.55}

\pgfmathsetmacro{\gateRadius}{0.125}
\pgfmathsetmacro{\swapRadius}{0.11}

\newcommand{\swapcross}[2]{%
    \draw[very thick,black]
        (#1-0.11,#2-0.11) -- (#1+0.11,#2+0.11);
    \draw[very thick,black]
        (#1-0.11,#2+0.11) -- (#1+0.11,#2-0.11);
}


\node[anchor=east,scale=1.2]
    at (-1.65,3.85) {(a)};

\node[anchor=east,scale=1.2]
    at (-1.65,-0.35) {(b)};

\node[scale=1.3]
    at (4.0,1.30) {$\Updownarrow$};


\begin{scope}[yshift=5.0cm]

    \pgfmathsetmacro{\ypone}{-1.10}
    \pgfmathsetmacro{\yptwo}{-1.95}
    \pgfmathsetmacro{\ypdots}{(\ypone+\yptwo)/2}
    \pgfmathsetmacro{\ypm}{-2.20}
    \pgfmathsetmacro{\ypq}{-2.45}
    \pgfmathsetmacro{\ypkone}{-2.70}
    \pgfmathsetmacro{\ypktwo}{-2.95}


    \draw[ultra thick,black]
        (-0.5,\dv) -- (\xktwo-0.13,\dv);
    \draw[ultra thick,black]
        (-0.5,0) -- (\xkone-0.13,0);
    \draw[ultra thick,black]
        (-0.5,\yq) -- (\xq-0.13,\yq);

    \draw[fill=white,thick]
        (-0.5,\yq) circle (0.07);

    \node[scale=1.1] at (-1.25,0.5*\dv) {$k$};
    \node[scale=1.1] at (-1.25,\yq) {$q$};

    \draw[decorate,
          decoration={brace,amplitude=3pt},thick]
        (-0.75,-0.10) -- (-0.75,\dv+0.10);

    \draw[decorate,
          decoration={brace,amplitude=3pt},thick]
        (-0.75,\yq-0.13) -- (-0.75,\yq+0.13);


    \foreach \x/\y in {
        1.5/\ypone,
        3.5/\yptwo,
        5.5/\ypm,
        \xq/\ypq,
        \xkone/\ypkone,
        \xktwo/\ypktwo
    }{
        \draw[ultra thick,black]
            (-0.5,\y) -- (\x-0.13,\y);

        \draw[fill=white,thick]
            (-0.5,\y) circle (0.07);
    }

    \node[scale=0.9,yshift=2.6pt]
        at (0.5,\ypdots) {$\vdots$};

    \draw[decorate,
          decoration={brace,amplitude=4pt},thick]
        (-0.75,\ypktwo-0.12)
        -- (-0.75,\ypone+0.12);

    \node[scale=1.1,text=photon]
        at (-1.25,-2.025) {$n$};


    \foreach \x/\lab in {
        0.5/1,
        2.5/{\dots},
        4.5/m,
        6.5/{m+1}
    }{
        \draw[thick,fill=mycolor1]
            (\x-0.5,-2*\dv-\gap)
            rectangle
            (\x+0.5,2*\dv);

        \node[scale=0.9]
            at (\x,-\gap/2) {$U_{\lab}$};
    }


    \foreach \x/\y in {
        1.5/\ypone,
        3.5/\yptwo,
        5.5/\ypm
    }{
        \filldraw[black]
            (\x,\yq) circle (2pt);

        \draw[thick,black]
            (\x,\yq) -- (\x,\y);

        \draw[thick,black]
            (\x,\y) circle (\gateRadius);
        \draw[thick,black]
            (\x-\gateRadius,\y)
            -- (\x+\gateRadius,\y);
        \draw[thick,black]
            (\x,\y-\gateRadius)
            -- (\x,\y+\gateRadius);
    }


    \draw[thick,black]
        (\xq,\yq) -- (\xq,\ypq);
    \swapcross{\xq}{\yq}
    \swapcross{\xq}{\ypq}

    \draw[thick,black]
        (\xkone,0) -- (\xkone,\ypkone);
    \swapcross{\xkone}{0}
    \swapcross{\xkone}{\ypkone}

    \draw[thick,black]
        (\xktwo,\dv) -- (\xktwo,\ypktwo);
    \swapcross{\xktwo}{\dv}
    \swapcross{\xktwo}{\ypktwo}


    \foreach \x/\y in {
        1.5/\ypone,
        3.5/\yptwo,
        5.5/\ypm
    }{
        \draw[photonleg]
            (\x+\gateRadius,\y) -- (\W,\y);
    }

    \foreach \x/\y in {
        \xq/\ypq,
        \xkone/\ypkone,
        \xktwo/\ypktwo
    }{
        \draw[photonleg]
            (\x+\swapRadius,\y) -- (\W,\y);
    }

\end{scope}


\begin{scope}

    \pgfmathsetmacro{\yout}{-1.25}


    \draw[ultra thick,black]
        (-0.5,\dv) -- (\xktwo,\dv);
    \draw[ultra thick,black]
        (-0.5,0) -- (\xkone,0);

    \foreach \x/\y in {
        \xktwo/\dv,
        \xkone/0
    }{
        \draw[photonleg]
            (\x,\y) -- (\x,\yout);

        \draw[fill=photon,draw=white,line width=0.2pt]
            (\x,\y) circle (0.08);
    }


    \draw[ultra thick,black]
        (-0.5,\yq) -- (\xq,\yq);

    \draw[photonleg]
        (\xq,\yq) -- (\xq,\yout);

    \draw[fill=photon,draw=white,line width=0.2pt]
        (\xq,\yq) circle (0.08);

    \draw[fill=white,thick]
        (-0.5,\yq) circle (0.07);

    \node[scale=1.1]
        at (-1.20,0.5*\dv) {$k$};
    \node[scale=1.1]
        at (-1.20,\yq) {$q$};

    \draw[decorate,
          decoration={brace,amplitude=3pt},thick]
        (-0.75,-0.10) -- (-0.75,\dv+0.10);

    \draw[decorate,
          decoration={brace,amplitude=3pt},thick]
        (-0.75,\yq-0.13) -- (-0.75,\yq+0.13);


    \foreach \x in {1,...,3}{

        \draw[thick,fill=mycolor1]
            (2*\x-2,-2*\dv-\gap)
            rectangle
            (2*\x-1,2*\dv);

        \draw[photonleg]
            (2*\x-0.5,\yq)
            -- (2*\x-0.5,\yout);

        \draw[fill=photon,draw=white,line width=0.2pt]
            (2*\x-0.5,\yq) circle (0.08);
    }

    \draw[thick,fill=mycolor1]
        (6,-2*\dv-\gap)
        rectangle (7,2*\dv);

    \node[scale=0.9]
        at (0.5,-\gap/2) {$U_1$};
    \node[scale=0.9]
        at (2.5,-\gap/2) {$U_{\dots}$};
    \node[scale=0.9]
        at (4.5,-\gap/2) {$U_m$};
    \node[scale=0.9]
        at (6.5,-\gap/2) {$U_{m+1}$};


    \draw[
        decorate,
        decoration={brace,amplitude=4pt,mirror},
        thick
    ]
        (1.4,\yout-0.12)
        -- (\xktwo,\yout-0.12);

    \node[scale=1.05,text=photon]
        at (4.85,\yout-0.55)
        {$n=m+k+q$ photons};

\end{scope}

\end{tikzpicture}%
}
}
\end{minipage}
\hfill%
%
%
\begin{minipage}[c]{0.56\textwidth}
\centering

\begin{minipage}[c]{0.07\linewidth}
    \centering
    {\small (c)}
\end{minipage}%
\hfill
\begin{minipage}[c]{0.91\linewidth}
    \centering
    \includegraphics[
        width=\linewidth
    ]{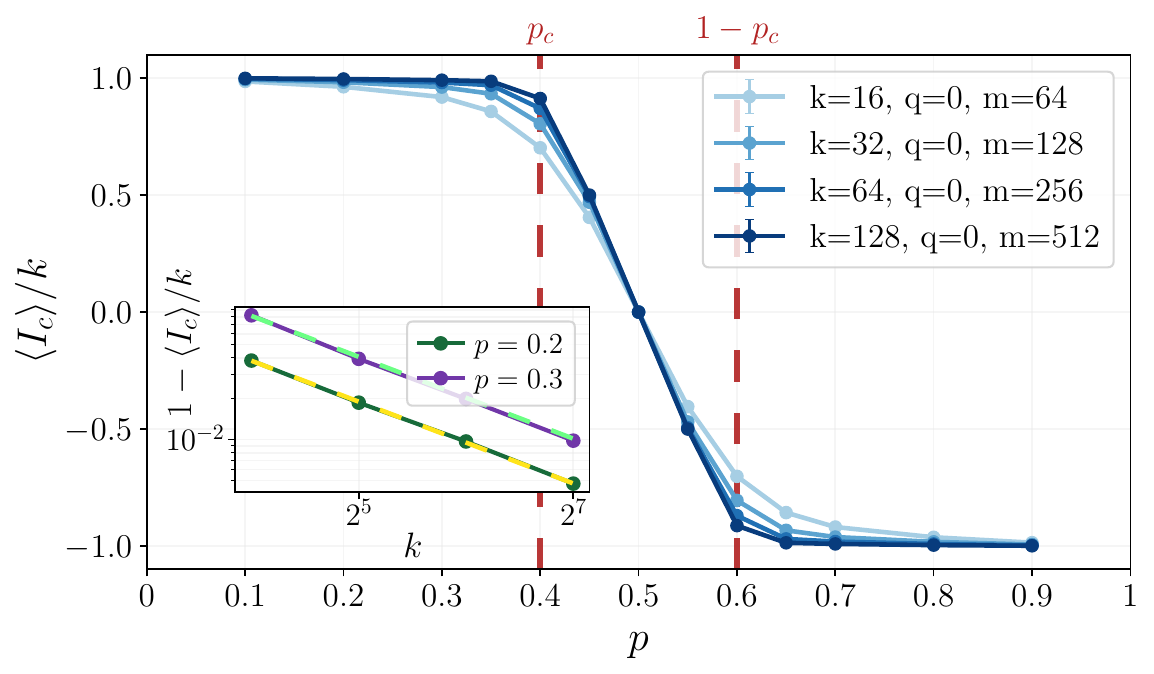}
\end{minipage}

\end{minipage}

\caption{
(a) Sequential encoding circuit: random unitaries $U_j$
acting on $k+q$ emitters alternate with the emission
of $m$ photons, followed by transfer of the emitter
register.
(b) Equivalent MPS representation, with bond dimension
$\chi=2^{k+q}$.
(c) Average coherent information density $I_c/k$
versus reset probability $p$, for $q=0$ and fixed
coding rate $r=k/n=1/5$.
Inset: corrections to $1-I_c/k=O(1/k)$ (dashed lines indicate the linear fit).
}
\label{fig: main}

\end{figure*}

\emph{Encoding architecture and noise.} Alice owns a register of $k+q$ emitter qubits and wishes to send the logical state encoded in the first $k$ of them to Bob. The remaining $q$ ancillary emitters are initialized in a fixed state, that we take to be $|0\rangle$. To send the message, Alice encodes the logical state into photons by iterating $m$ times the following two steps: (i)~apply a unitary $U_j$ to the emitters; (ii)~emit a photon from a selected emitter qubit $e$ according to 
\begin{equation}\label{eq:copy_mapping}
|0\rangle_e \to |0\rangle_e |0\rangle_{\varphi}, \qquad
|1\rangle_e \to |1\rangle_e |1\rangle_{\varphi},
\end{equation}
where $\varphi$ denotes the emitted photon. This map is a copy tensor between the emitter and the photon or, equivalently, a CNOT with the emitter as control and a photon qubit in $|0\rangle$ as target. Finally, Alice applies a last unitary $U_{m+1}$ on the emitters, whose state is then transferred to $k+q$ further photons (corresponding to SWAP gates in the circuit representation). Bob thus receives $n=m+k+q$ photons. The full procedure can be represented as in Fig.~\ref{fig: main}.
The logical state is thus encoded in an entangled state of the $n$ photons, which has the form of a Matrix Product State (MPS) with bond dimension $\chi=2^{k+q}$~\cite{Collura_2024, Misguich_2026}. The bond acts as a quantum memory that mediates correlations among the photons. The emission~\eqref{eq:copy_mapping} and the final state transfer have been realized in several platforms, such as atoms or ions in optical cavities, solid-state color centers, semiconductor quantum dots and superconducting circuits with microwave photons~\cite{Wilk_2007, Ritter_2012, Thomas_2022, Stute_2013, Kurz_2014, Schwartz_2016, Besse_2020, Kurpiers_2018, Huet_2025, OSullivan_2025, Vasconcelos_2020}. The full encoding is given by the isometry $V=U\big(\Id_k\otimes|0\rangle^{\otimes(n-k)}\big)$, with $U$ the overall circuit. The $n-k=q+m$ ancillas are the $q$ emitters and the $m$ photons.
Photons are then lost independently with probability $p$, each loss being modeled by a \emph{heralded reset channel}, $\mathcal E(\rho)=(1-p)\,\rho\otimes|0\rangle\langle0|_f+p\,\Tr(\rho)\,|0\rangle\langle0|\otimes|1\rangle\langle1|_f$~\cite{Wilde_2016}, where the heralding is natural since photons are transmitted in a sequence of well-defined time slots, allowing the receiver to flag missing qubits~\footnote{Conventional heralded erasures that replace lost qubits by a maximally mixed state could also be equivalently considered. We focus on resets to pure states, which may
be simpler to implement at the receiving light--matter
interface. The two channels are equivalent under local operations on the output, as they only differ by the appended state and the information on the flagged qubits is always fully lost.}. 
We consider a randomized version of this encoding protocol, where each unitary $U_j$ is drawn independently and uniformly from the Clifford group $\Clifford_{k+q}$, i.e.\ the group of unitaries that map Pauli operators to Pauli operators (up to phases). The result is then a stabilizer code, allowing efficient simulation and efficient decoding~\cite{Aaronson_2004}.

\emph{Relation to other codes}. 
This construction provides a constrained realization of random quantum coding. Unconstrained random codes achieve optimal asymptotic protection against erasures and extensive code distance~\cite{Bennett_1997,Hayden_2008,Calderbank_1996}, at the cost of complex implementations in order to produce nonlocal stabilizers and logical operators, complicating also their decoding.
Recent works have shown that low-depth brickwork
circuits can retain strong error-correcting properties~\cite{Gullans_2021, Nelson_2025, Darwaman_2024, Liu_2026}. Our sequential architecture explores a different constraint on random circuits, with correlations between physical qubits generated through successive emissions and mediated by a finite emitter register. This sequential encoder belongs to the broad family of tensor-network codes~\cite{Ferris_2014, Farrelly_2021}, and is closely related to quantum convolutional codes, which also employ repeated operations and a finite memory, but typically process logical inputs using a fixed encoding, rather than independently randomized unitaries~\cite{Ollivier_2003, Forney_2007}. It is also related to holographic tensor-network codes~\cite{Pastawski_2015, Hayden_2016}, as logical information is introduced at a boundary and distributed through the virtual bonds.

\emph{Quantifying information transmission.}
Encoding and noise define a channel $\Lambda_U$ from Alice's $k$ logical qubits, denoted $A$, to Bob's output $B$, consisting of the $n$ photons and their flags. To quantify the performance of the protocol, let Alice's input state be $\rho_A$, purified by a reference system $R$ into $|\psi\rangle_{RA}$. The reference and the photons start in the pure encoded state $|\Psi\rangle=(\Id_R\otimes V)|\psi\rangle_{RA}$. After the noise, the joint state of $R$ and $B$ is $\rho_{RB}=(\Id_R\otimes\mathcal E^{\otimes n})\big(|\Psi\rangle\langle\Psi|\big)$, with $\rho_B=\Tr_R\rho_{RB}=\Lambda_U(\rho_A)$. The amount of information preserved by the channel is quantified by its coherent information $I_c(\rho_A,\Lambda_U) := S(\rho_B)-S(\rho_{RB})$. Optimized over the input state it, defines the quantum capacity through $\mathcal{Q}(\Lambda)=\lim_{N \to \infty } N^{-1} \max_{\rho} [ I_c(\rho,\Lambda^{\otimes N})]$~\cite{Lloyd_1997,DevetakShor_2005}, limiting the logical information that can be transmitted through the channel.  For heralded resets with probability $p$, $\mathcal{Q}(p)=\max\{0,1-2p\}$~\cite{Bennett_1997,Wilde_2016}.
We choose as input state $k$ Bell pairs, so that $|\psi\rangle_{RA}=|\Phi_k\rangle$, with $|\Phi_k\rangle=|\phi_+\rangle^{\otimes k}$, $|\phi_+\rangle = (|00\rangle+|11\rangle)/\sqrt{2}$, and $\rho_A=\Id_A/2^k$.
A maximum $I_{\mathrm c}(\rho_A,\Lambda_U)=k$ corresponds to perfect protection of the logical information, and an optimal decoding channel $\mathcal{D}_U$ that fully recovers the input state can be constructed~\cite{Wilde_2016}. The entanglement fidelity $F_{\mathrm e}(U)=\langle\Phi_k|[\Id_R\otimes(\mathcal D_U \circ\Lambda_U)](|\Phi_k\rangle\langle\Phi_k|)|\Phi_k\rangle$ measures the overlap of the decoded output state with the reference Bell pair. A small coherent information deficit $k-I_c$ guarantees high quality recovery, because there exists a high-fidelity decoder for which $1-F_{\mathrm e}\le2\sqrt{k-I_c}$~\cite{Barnum_2000}. Conversely, a finite deficit forbids full recovery, since the quantum Fano inequality implies $1-F_{\mathrm e}\ge f^{-1}(k-I_c)$, for $f(x)=2h_2(x)+2x\log_2(4^k-1)$~\cite{Schumacher_1997,Barnum_1998}, with $h_2$ the binary entropy. To compute $I_c$ for a fixed encoding, we use the fact that $\rho_B$ and $\rho_{RB}$ are block diagonal in the erasure flags, obtaining (see End Matter)
\begin{equation}
\label{eq:ic}
I_c=\sum_E p(E)\,\big[S(\Psi_{RE})-S(\Psi_E)\big] \, ,
\end{equation}
where $E$ labels the set of erased (reset) photons, $p(E)=p^{|E|}(1-p)^{n-|E|}$ its probability, and $\Psi_X$ the reduced state of the noiseless encoded state $|\Psi\rangle$ on subsystem $X$.
While the above quantities are defined for a fixed encoding, in the following we consider random (Clifford) encoders and define the averages $I_c\equiv\Ex_U[I_c(\rho_A,\Lambda_U)]$ and $F_{\mathrm e}\equiv\Ex_U[F_{\mathrm e}(U)]$. Both bounds for $F_{\mathrm e}$ also hold for these averages, by Jensen's inequality, since $\sqrt{\cdot}$ and the right-hand side of the Fano bound are concave. \\


\emph{Simulations and decoding.}
By restricting the unitaries to the Clifford group,
$U_j\in\Clifford_{k+q}$, the entire protocol can be efficiently
simulated within the stabilizer formalism~\cite{Aaronson_2004}.
We initialize $k$ Bell pairs between the logical qubits and a reference system, apply the encoding circuit, and sample the heralded resets, implemented by $Z$ measurements followed by $X$ gates conditioned on the outcome being $-1$.

The noisy output state can also be efficiently decoded by exploiting the stabilizer structure and the heralding information~\cite{Gottesman_1997, Delfosse_2020, Gullans_2021}. Since resets completely erase the information stored in the affected qubits $E$, correcting them is equivalent to correcting arbitrary Pauli errors supported on $E$. Bob has access to the classical flags identifying $E$ and can measure the stabilizers of the code, obtaining an error syndrome. The recovery problem is then to determine whether this information uniquely identifies the effective logical action of the error. Thanks to the stabilizer structure, this reduces to linear algebra over $\mathbb F_2$, with the heralding restricting the possible errors to those supported on $E$. If the syndrome determines a unique logical action, it is possible to unambiguously apply the corresponding Pauli correction and decoding succeeds. Otherwise, we declare failure, which happens with a probability $P_{\rm fail}$, determined by stochastic noise and encoder realizations%
~\footnote{When decoding fails, one may still try to infer the most likely logical error among the allowed ones, improving the output fidelity. For simplicity we do not attempt probabilistic decoding, therefore our decoder is by construction suboptimal. Because of this choice the behavior of the entanglement fidelity is completely reflected in the simpler observable $1-P_{\rm fail}$.}.
From the simulated final state we measure $P_{\rm fail}$ and $F_e$. The coherent information is numerically accessible and can be sampled thanks to Eq.~\eqref{eq:ic}, which also implies that $P_{\rm fail} \le k-I_{\rm c}$. For details on the decoding procedure and on these observables we refer to the Supplemental Material.

 \begin{figure}[t!]
\centering

    \includegraphics[width=0.48\textwidth]{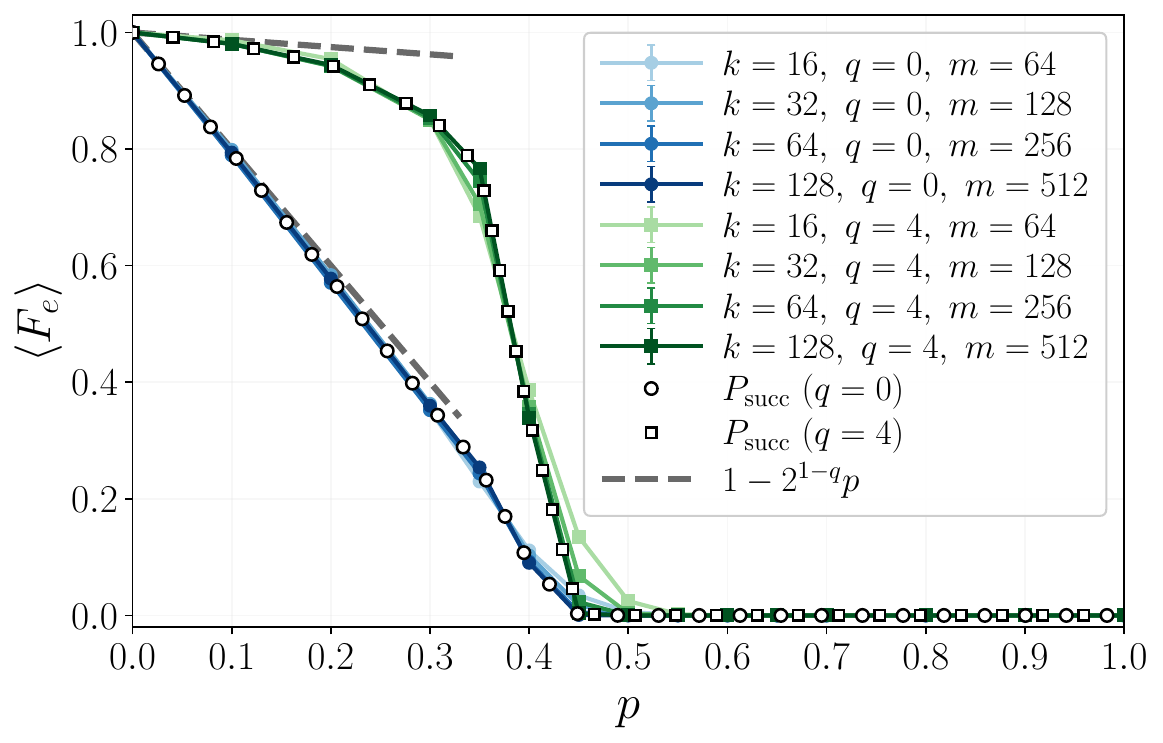}
    \includegraphics[width=0.48\textwidth]{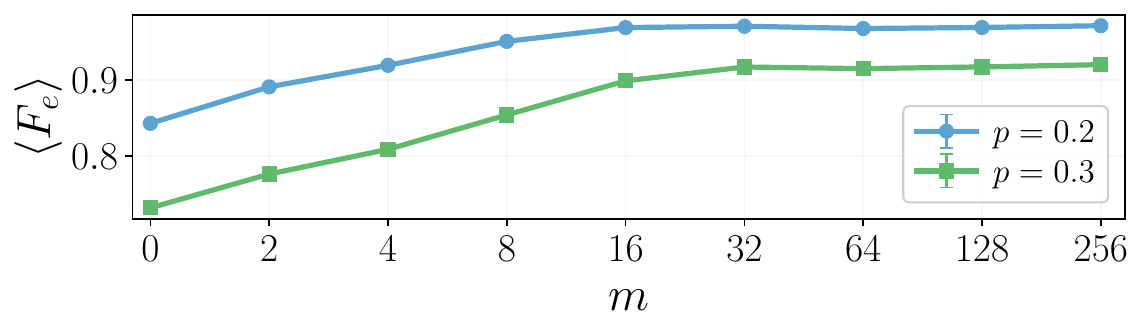}

\caption{
(a) Average entanglement fidelity $F_{\rm e}$ versus reset probability $p$ for fixed $q$ and $m\propto k$.
(b) $F_{\rm e}$ for $k=1,\,q=4$, showing the improvement of recovery and saturation for an increasing number $m$ of photons.}
\label{fig: F_e}
\end{figure}

\emph{Numerical results.}
Emitting photons is sufficient to drive an error-correction phase transition in the system, with a protected phase where only a subextensive fraction of information is lost. The ancillary emitters act as an independent knob which allows to protect the residual. We discuss first the case when all emitters contain only logical information ($q=0$). 

Fig.~\ref{fig: main} shows the coherent information density $I_{\mathrm c}/k$ as a function of the reset probability $p$ for a fixed coding rate $r=k/n$, revealing three phases: a protected phase, where $I_c/k\to1$ while $p<p_c$, an intermediate phase with partial protection, and a phase with complete information loss, where $I_c/k \to -1$ for $p>1-p_c$. In the protected phase $I_c\sim k$ at leading order, hence the MPS encoding is shielding the $k$ input logical qubits, up to subleading corrections in $k$. 
Similar coding transitions appear in global random codes and shallow brickwork circuits~\cite{Calderbank_1996, Gullans_2021, Darwaman_2024, Nelson_2025, Liu_2026}. Unlike these architectures, which complete their information scrambling before releasing the encoded output qubits, sequential encoders emit photons one at a time, with interactions mediated by a limited memory register. Once emitted, a photon cannot participate in subsequent scrambling operations, making earlier photons potentially more vulnerable to errors.
Remarkably, sequential encoding generates a protected phase that also extends up to the quantum capacity threshold $r=k/n \le \mathcal{Q}(p)=1-2p$, despite the limited scrambling available.

Nevertheless, extensive protection does not guarantee complete recovery of the entire logical state. As we see in Fig.~\ref{fig: F_e}, the output entanglement fidelity $F_{\rm e}$ remains bounded away from $1$ even as the number $m$ of emitted photons increases. Consistently with the Fano inequality, this is associated with a finite information deficit $k - I_c=O(1)$, corresponding to subleading $O(1/k)$ corrections of the coherent information density, highlighted in Fig.~\ref{fig: main}. This is related to the just mentioned vulnerability of the first emitted photons, as we derive in the End Matter. Logical information is lost whenever a logical operator was fully supported in the erased qubits. When $q=0$ the first emitted photon always hosts a localized logical operator and loss patterns containing it are therefore uncorrectable, implying $P_{\mathrm{fail}}\ge p$. Without attempting recovery on occasions of failure, the entanglement fidelity behaves like the success probability $1-P_{\rm fail}$, explaining the bounded fidelity. Later photons are exponentially less sensitive to this: the probability that the $j$-th photon supports a nontrivial logical operator is $P_j = b_k^{j-1}$ with $b_k<1/2$. Analyzing localized operators also allows to derive $F_{\rm e}\approx 1-P_{\rm fail}\sim 1-2p$ for small $p$.

\begin{figure}[t!]
\centering
\includegraphics[width=0.48\textwidth]{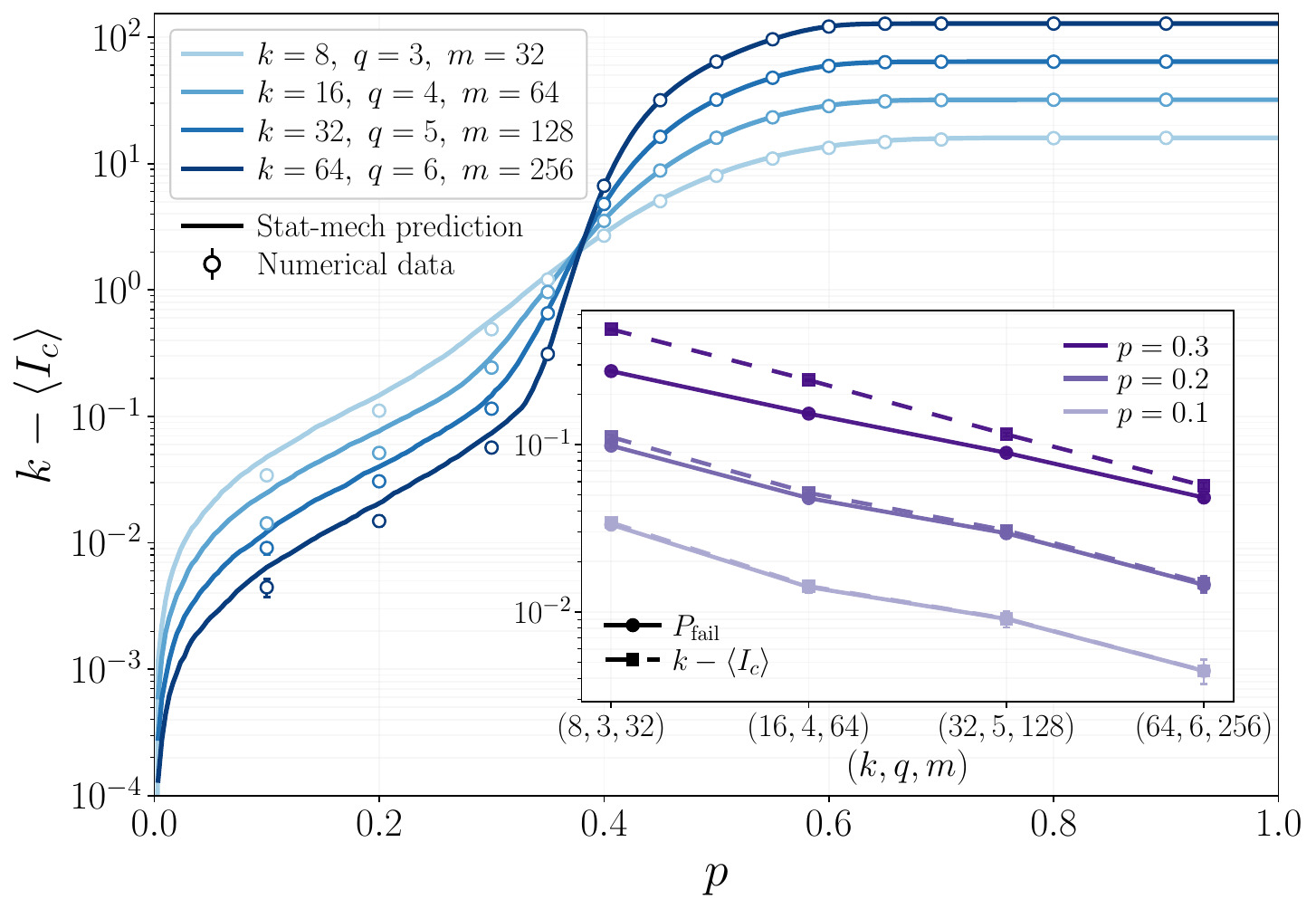}
\caption{
Average coherent-information deficit $k-I_c$
versus reset probability $p$, comparing stabilizer
simulations with the
prediction of Eq.~\eqref{eq:Icfinale}.
Inset: Exponential suppression of the information deficit
and decoding failure for a logarithmically growing
auxiliary register.
}
\label{fig: q>0}
\end{figure}

To suppress these residual errors, we introduce
$q>0$ auxiliary emitters, which enlarge the quantum
memory available for scrambling. The corresponding
lower bound on the failure probability becomes
$P_{\rm fail}\ge p\,\frac{2^q(4^k-1)}{4^{k+q}-1} \sim p\,2^{-q}$ (see End Matter), allowing the failure floor to decrease exponentially with $q$.
Fig.~\ref{fig: F_e} shows that, at every fixed $q$,
emitting more photons increases $F_{\rm e}$, improving recovery compared to the relative all-to-all encoder on the same emitter register, before saturating for large enough $m$. Increasing the ancillary emittersl lowers the plateau exponentially. In particular, the results in Fig.~\ref{fig: q>0} are consistent with asymptotically reliable recovery for any subextensively growing auxiliary register,
such as $q\sim\log_2 k$, without changing the
asymptotic coding rate. The location of the threshold is unaltered, hence the code achieves the quantum capacity of the heralded reset channel. 
We remark that the protection achieved in this regime is genuinely distinct from all-to-all random coding: even if the bond dimension increases, in this scaling limit the MPS does not converge to a global unitary and the encoder remains sequentially constrained
\footnote{The MPS encoder has bond dimension $2^{k+q}$ and $m$ physical legs. If the physical legs, i.e. the emitted photons, were generated by a global encoding isometry, a cut between two legs would require a Schmidt-rank exponent as large as $k+\lfloor(q+m)/2\rfloor$, while with the sequential encoder the exponent is fixed at $k+q$. Their difference is $\lfloor (m-q)/2\rfloor$, that is also extensive in our scaling limit $m\sim k,\,q=o(k)$, therefore this protected phase arises in a regime where the encoder remains sequentially constrained.}.


\emph{Statistical mechanics model.}
The performance of the code can be derived from a model similar to those developed for random tensor networks and circuits~\cite{Hayden_2016,Nahum_2017,Vasseur_2019,Zhou_2019,Bao_2020, Fisher_2023}, which differs from conventional
statistical-mechanics descriptions of error
correction
~\footnote{In the conventional statistical-mechanics approaches to quantum error correction~\cite{Dennis_2002,Stace_2009,Chubb_2021}, the decoding problem for a fixed stabilizer code under Pauli noise is mapped onto a disordered spin
model, with degrees of freedom associated with
stabilizer generators. Here, instead, the spins
emerge from averaging over random encoding
unitaries, and the resulting partition functions
describe the coherent information rather than
the probabilities of logical error classes.}.
We start from Eq.~\eqref{eq:ic}. For Clifford encoders, $|\Psi\rangle$ is a stabilizer state, so every $\Psi_Y$ has a flat entanglement spectrum, and $S(\Psi_Y)=-\log_2\Tr\Psi_Y^2$. Replacing the quenched average over encoders with the annealed one%
~\footnote{The target observables are quenched averages
$\mathbb E_U[S(\Psi_Y)]=-\mathbb E_U[\log_2\Tr\Psi_Y^2]$, which
can be approximated by annealed averages, $-\log_2\mathbb E_U[\Tr\Psi_Y^2]$, when the purity is self-averaging, i.e., every realization converges to the mean with relative variance vanishing faster than $1/|Y|$. This assumption holds in this case, as can be tested either analytically by calculating fluctuations through higher moments of the purity, or observing numerically their exponential decay. The agreement between analytical predictions and simulation data provides also an a posteriori consistency check.
}
, we obtain
\begin{equation}
\label{eq:Ic_pur}
I_c\simeq\sum_E p(E)\,\big(\log_2\Pur_E-\log_2\Pur_{RE}\big) \, ,
\end{equation}
where $\Pur_Y=\Ex_U\big[\Tr\Psi_Y^2\big]$ is the average purity of subsystem $Y$ (either $E$ or $RE$). This term involves two replicas of the state, i.e.\ each unitary $U_j$ enters through $(U_j\otimes U_j^*)^{\otimes2}$. Averaging over uniformly random Clifford unitaries, $\Ex_{U_j\sim\Clifford_{k+q}}\big[(U_j\otimes U_j^*)^{\otimes2}\big]$ reduces to a linear combination of two operators acting on the replicas: the identity ($e$) and the swap ($s$)~\cite{Fisher_2023}. Each unitary $U_j$ is thus replaced by a variable $\sigma_j\in\{e,s\}$, and the purities become weighted sums over all configurations $\sigma_1\cdots\sigma_m$, i.e.\ partition functions of a classical Ising-like chain. These can be expressed as a product of transfer matrices:
\begin{equation}\label{eq:chain}
\Pur_Y=v_Y^{T}\,T_1T_2\cdots T_m\,w\, , \quad Y \in \{E, RE \} \, .
\end{equation}
The matrix $T_j \in \mathbb{R}^{2\times 2}$ depends only on whether the photon $j$ is erased. The left boundary vector $v_Y\in\mathbb{R}^2$ accounts for the reference, favoring $e$ in $\Pur_E$ (where $R$ is traced out) and $s$ in $\Pur_{RE}$ (where $R$ is included). 
We analyze Eq.~\eqref{eq:chain} for large $\chi=2^{k+q}$ at leading order. In this regime the statistical model simplifies. Each photon acts as a local field: an erased photon favors $s$, a kept one favors $e$, and each mismatch between the field and $\sigma_j$ reduces the weight by a factor $1/2$. A domain wall between $e$ and $s$ costs a factor of order $1/\chi$, and a wall from $s$ to $e$ is possible only at an erased photon. The purities are dominated by few configurations (see the Supplemental Material for technical details). In $\Pur_E$, the uniform configuration $e\cdots e$ dominates, yielding $\Pur_E\simeq2^{-|E|}$. In $\Pur_{RE}$, the same configuration has weight $2^{-k-|E|}$, because $R$ is mismatched, and two other configurations compete with it. The first is a domain of $s$ that starts at the left boundary and ends at an erased photon $j$: its wall costs $2^{-(k+q)}$, but matching the reference gains $2^{k}$, so the net cost is only $2^{-q}$. The second is the uniform configuration $s\cdots s$. Collecting these terms, we obtain $\Pur_{RE}\simeq2^{-k-|E|}Z_E$ with
\begin{equation}\label{eq:Z}
Z_E=\underbrace{1}_{\eee}+\sum_{\substack{j\in E \\ j\le m}}\underbrace{2^{\Delta_j-q-1}}_{\sej}+\underbrace{2^{k+\Delta_n}}_{\sss}
\end{equation}
where the configurations are sketched below their weights (blue: $e$, pink: $s$). $\Delta_j$ denotes the number of erased minus kept photons among the first $j$. Together with $\Pur_E\simeq2^{-|E|}$, Eq.~\eqref{eq:Ic_pur} gives
\begin{equation}\label{eq:Icfinale}
I_c\simeq k-\sum_E p(E)\,\min\{\log_2 Z_E,\;2k\},
\end{equation}
where the minimum enforces the bound $I_c\ge-k$. The three terms in Eq.~\eqref{eq:Z} have a direct meaning: the logical information is hidden from the erased photons ($\eee$), partially leaks through an erased photon $j$ ($\sej$), or is entirely carried by the erased photons ($\sss$). As $j$ increases, $\Delta_j$ can be thought of as a random walk: it increases by $1$ if photon $j$ is erased (probability $p$) and decreases by $1$ if it is kept (probability $1-p$). Each step has mean $2p-1$, so that $k+\Delta_n=n[r-(1-2p)]+O(\sqrt n)$ with $r=k/n$. For $p<p_c=(1-r)/2$ the last term in Eq.~\eqref{eq:Z} vanishes exponentially in $n$ and $I_c/k\simeq1$. For $p>p_c$ instead it dominates, and $I_c/k\simeq(1-2p)/r$. The threshold $p_c$ is the capacity of the erasure channel~\cite{Bennett_1997,Wilde_2016}, and results from the competition between the two uniform configurations $e\cdots e$ and $s\cdots s$. Below this value, the coherent information deficit is
\begin{equation*}
\label{eq:deficit}
1-\frac{I_c}{k}\simeq\frac1k\,\Ex_E[\log_2\big[1+2^{-q}Z\big]]\,\,,\quad Z=\sum_{\substack{j\in E \\ j\le m}} 2^{\Delta_j-1}.
\end{equation*}
Since the walker drifts downwards for $p<1/2$, $Z$ is typically of order one, and the deficit is $O(2^{-q}/k)$. A few spare qubits in the register thus suppress the leakage exponentially. At small $p$ the bound $P_{\rm fail}\le k-I_c$ is tight to leading order, yielding
$P_{\rm fail}\simeq 2^{1-q}p$. \\

\emph{Conclusions.}
We have characterized the protection of quantum information by random MPS encoders, combining efficient stabilizer simulations with an analytical mapping to a classical statistical-mechanics model. 
The architecture is natural for photonic quantum communication based on sequential emission protocols, but not limited to this context.
%
Remarkably, the encoding allows for a protected phase at finite coding rate that extends up to the quantum capacity threshold, despite the limited scrambling imposed by sequential emission
and the vulnerability of early photons. A subextensive information deficit prevents reliable recovery of the entire logical state at finite size, but is suppressed exponentially by increasing the number of auxiliary emitters. Asymptotically reliable
transmission can thus be achieved with a logarithmically growing auxiliary register, while the encoder remains genuinely constrained
by its sequential MPS structure.
Further improvements may be achieved by engineering the emitter unitaries rather than sampling them randomly. While we have focused
on random Clifford encoders for efficient simulation and decoding, the statistical-mechanics approach also extends to Haar-random
unitaries, whose tensor-network structure may offer new possibilities for efficient decoding.

\section{Acknowledgements}
LL was funded by the project E25R321A - INTERREG Up-
QuantVal. GP was supported by the French National
Research Agency under the Investments of the Future
Program projects ANR-21-ESRE-0032 (aQCess), ANR-
22-CE47-0013-02 (CLIMAQS), and ANR-22-CMAS-0001
France 2030 (QuanTEdu-France), the EU project Q-
PLANET SGA1, funded under Horizon Europe and the Chips
Joint Undertaking with Grant Agreement ID 101291743. JDN, AS, and GL are funded by ERC StG 101042293–HEPIQ and ANR-22-CPJ1-0021-01.
This work was granted access to the HPC resources of IDRIS under allocations AD010613967R3 and AD010914149R2 and to those of the Centre de Calcul de CY Cergy Paris Université. We acknowledge the use of ChatGPT models GPT-6 Luna, GPT-6.2 Sol, and Claude models 5.2 Fable, 5.5 Opus for assistance in generating and optimizing the code, checking the derivations, and improving the presentation of the results. The authors take full responsibility of the content of the manuscript.

\bibliography{newbib}

\newpage
\clearpage
\appendix 

\onecolumngrid

\begin{center}
    {\large\bfseries End Matter}
\end{center}

\vspace{2em}

\twocolumngrid

\subsection{Proof of Eq.\eqref{eq:ic}}
\label{sec: proof ic}

Let $F$ denote the flags, $E$ the set of erased photons, and $K=E^c$ its complement. Decomposing over the possible $E$ yields $\rho_{RB}=\sum_E p(E)\,\Psi_{RK}\otimes|0\rangle\langle0|^{\otimes E}\otimes|E\rangle\langle E|_F$ where $p(E)=p^{|E|}(1-p)^{n-|E|}$, $\Psi_X$ is the reduced state of $|\Psi\rangle$ on $X$, and $|E\rangle_F$ is the flag string with $f_i=1$ for $i\in E$ and $f_i=0$ otherwise. Since flag strings of different $E$ are orthogonal, $\rho_{RB}$ and $\rho_B$ are block diagonal, and since the reset photons are in a pure state $S(\rho_{RB})=H(p)+\sum_E p(E)\,S(\Psi_{RK})$ and $S(\rho_{B})=H(p)+\sum_E p(E)\,S(\Psi_{K})$, with $H(p)$ the Shannon entropy of $p(E)$. The Shannon terms are canceled in $I_c=S(\rho_B)-S(\rho_{RB})$. Since $|\Psi\rangle$ is pure on $R\cup K\cup E$, we have $S(\Psi_K)=S(\Psi_{RE})$ and $S(\Psi_{RK})=S(\Psi_E)$, and using $S(\Psi_R)=k$,
\begin{align}\label{eq:icE}
\begin{split}
I_c &=\sum_E p(E)\,\big[S(\Psi_{RE})-S(\Psi_E)\big]
\end{split}
\end{align}
or equivalently $I_c =k-\sum_E p(E)\, I(R{:}E)_\Psi$, with $I(R{:}E)_\Psi=S(\Psi_R)+S(\Psi_E)-S(\Psi_{RE})$. \\

\subsection{Information localized on early photons}
\label{app: logical operators}

When the unitaries $U_j\,,\,\,j=1,\dots,m$ of the encoder of encoder are sampled from the Clifford group on the $a=k+q$ emitters, it is simple to understand the structure of the logical operators of the code that happen to be localized on a single photon. Their presence is a weakness of the encoder, since lost qubits lead to logical errors whenever a local operator was fully supported on them. In this section we prove that the $j$-th emitted photon hosts a localized logical operator with probability
\begin{equation}
    P_j
    =
    K_{k,q}\,b_{k,q}^{j-1}\,,
\end{equation}
where 
\begin{equation}
    K_{k,q}=
    \frac{2^q(4^k-1)}{4^{k+q}-1}\,,\quad b_{k,q} = \frac{2\,4^{k+q-1}-1}{4^{k+q}-1}\,.
\end{equation}
We assume that the $k$-th qubit is always the control of emission, so that the encoder explicitly is
\begin{equation}
    V_{(m)}=U_{m+1}G_mU_m\cdots U_2G_1U_1,
\end{equation}
where we have denoted for short $G_j=\mathrm{CNOT}_{k\to b+j}$.
As a warm-up example, Consider the Pauli operator on the first emitted photon $Z_{k+1}$, which is independent of all operations undergone by the later photons. Since the emission is equivalent to a CNOT, backward propagation through the encoder gives
\begin{equation}
    V_{(1)}^\dagger Z_{k+1}V_{(1)}
    =
    \bigl(U_1^\dagger Z_kU_1\bigr)\otimes Z_{k+1},
\end{equation}
with identities on the remaining input photons, where $k$ labels the chosen emitter qubit and $U_1$ is the first emitter Clifford. Since all photonic qubits are initialized in $|0\rangle$, the input $Z$
factor acts trivially. For $q=0$ the emitter input only carries logical information, so $U_1^\dagger Z_0U_1$ is necessarily a nontrivial logical Pauli, and $Z_{k+1}$ is a physical representative of a logical operator supported entirely on the first photon. Every loss pattern containing this photon is therefore uncorrectable, implying 
\begin{equation}
\label{eq: Pfail lower bound q=0}
    P_{\mathrm{fail}}\ge p.
\end{equation}
Later photons are exponentially less susceptible to host a localized logical operator. To determine whether the $j$-th emitted photon (corresponding to qubit $a+j$) hosts one, we propagate the candidate physical error operators $X_{a+j}$, $Y_{a+j}$, and $Z_{a+j}$ backwards through the circuit. Define the partial encoder $V_{(j)}=G_jU_j\cdots G_1U_1$, ending immediately after the $j$th emission. All gates after it act trivially on $a+j$, so for any Pauli $P_{a+j}$ there supported,
\begin{equation}
    V_{(m)}^\dagger P_{a+j}V_{(m)}
    =
    V_{(j)}^\dagger P_{a+j}V_{(j)}.
\end{equation}
Conjugating through the emission gate gives
\begin{align}
    G_j^\dagger X_{a+j}G_j &= X_{a+j},\\
    G_j^\dagger Y_{a+j}G_j &= Z_kY_{a+j},\\
    G_j^\dagger Z_{a+j}G_j &= Z_kZ_{a+j}.
\end{align}
All earlier gates leave the resulting factor on qubit $a+j$ unchanged, which is therefore applied directly to the ancillary qubit freshly initialized in $|0\rangle$. A factor $X_{a+j}$ or $Y_{a+j}$ anticommutes with the input stabilizer $Z_{a+j}$, flipping the corresponding encoded stabilizer $V_{(m)}Z_{a+j}V_{(m)}^\dagger$, therefore these are detectable errors and cannot be logical operators. The only candidate for a logical operator is $Z_{a+j}$, because its input photon factor acts trivially on $|0\rangle$. 

By commuting it with $G_j$, the emitter factor $Z_k$ becomes $P=U_j^\dagger Z_kU_j$ after passing also through $U_j$.
Two conditions must hold for this to be a logical operator: (i) the factors generated by backwards propagation on all other ancillary qubits must commute with the stabilizers, (ii) the resulting unitary on the emitters must have a non-trivial logical action. 

When the emitter Pauli $P$ passes backward through $G_\ell=\mathrm{CNOT}_{k\to b+\ell}$ for $\ell<j$, an $X$ is generated on the qubit $q+\ell$ if the factor of $P$ on the control is $X_k$ or $Y_k$. Such an $X$ anticommutes with the input stabilizer $Z_{a+\ell}$ and would be detectable. The condition at each earlier emission is therefore $P|_k\in \{\mathbb 1_k,Z_k\}$. $P$ is a uniformly generated non-identity Pauli string, so it has $4^a-1$ equally likely possibilities. Two of them satisfy the requirement on qubit $k$, on the other emitters there are $4^{a-1}-1$ possible strings. The probability of non generating a detectable error through one earlier emission is thus
 \begin{equation}
        b_a=\frac{2\,4^{a-1}-1}{4^a-1}.
 \end{equation}
When this holds, $G_\ell$ leaves the emitter Pauli unchanged, then $U_\ell^\dagger$ conjugates it to another nonidentity emitter Pauli, that will have to be back propagated through $U_{\ell-1}$. Iterating this counting, we obtain a probability $b_a^{j-1}$ of not flipping any of the stabilizers $a+1,\dots,a+l$ (and trivially $a+l+1,\dots,a+m$) associated to the emitted photons. 
After the last backward conjugation by $U_1^\dagger$, the emitter Pauli is again uniform among nonidentity strings, conditional on passing the earlier tests. Its factor on each of the $q$ emitter ancillas must be $\mathbb 1$ or $Z$, and its restriction to the $k$ logical inputs must differ from the identity. There are $2^q$ choices for the ancillary part and $4^k-1$ for the logical part. The conditional probability of this final requirement is
\begin{equation}
        K_{k,q}=\frac{2^q(4^{k}-1)}{4^{k+q}-1}.
\end{equation}
Overall, the probability that $Z_{a+j}$, acting after the encoding on the $j$-th photon, is a logical operator is thus $P_j = K_{k,q}\,b_a^{j-1}$, proving the initial statement.

From this, we can also derive that $F_{\rm e}\approx 1-P_{\rm fail}\sim 1-2p$ at first order in $p$. Since $P_j = b_k^{j-1},\, b_k\to 1/2^-$ exponentially fast in $k$, the probability that only one photon is lost and that photon hosted a logical operator is $\sum_{j=1}^{m} p(1-p)^{n-1} P_j = p(1-p)^{n-1}\sum_{j=1}^m a_k^{j-1}$, and $a_k\approx1/2$ exponentially fast in $k$, so at leading order in $p$ for a fixed $k$ we get $p\sum_{j=1}^m 1/2^{j-1}\approx 2p$ when $m$ is large enough. For a fixed $k,m$ this is the leading contribution in $p$ to $P_{\mathrm{fail}}$, because contributions involving two-photon losses (and logical operators with two-photon support) will be weighted by $p^2(1-p)^{n-2}\sim p^2$. Notice that in principle we should also include the contribution from losses of single-qubit logical operators in the emitter register after the encoding, because it is still a term of order $p$. However its contribution is negligible because suppressed both in $m$ and in $k$: after having emitted many photons the emitters have only a small amount of information left, moreover the unitaries acting on the emitters are global in that register, therefore the logical operators are fully scrambled and it is unlikely to have them localized.


\clearpage
\onecolumngrid

\begin{center}
    {\large\bfseries Supplemental Material}
\end{center}

\setcounter{secnumdepth}{2}
\setcounter{section}{0}
\renewcommand{\thesection}{S\arabic{section}}
\renewcommand{\appendixname}{}

\setcounter{equation}{0}
\renewcommand{\theequation}{S\arabic{equation}}

\setcounter{equation}{0}
\renewcommand{\theequation}{S\arabic{equation}}

\vspace{0.5em}

Here we provide technical details
supporting the results presented in the main text.
Section~\ref{sec: SM decoding} describes the stabilizer
decoding procedure for heralded resets. Section~\ref{sec: SM observables} derives the relation
between coherent information and decoding ambiguity
and explains the numerical evaluation of the observables, including also the entanglement fidelity.
Section~\ref{sec: SM statmech} describes in detail the
statistical-mechanics model, including the transfer
matrices, boundary conditions, and asymptotic analysis.

\vspace{2em}

\twocolumngrid

\section{Details on decoding}
\label{sec: SM decoding}

The code is defined by the stabilizer generators of the encoded state $S_j=UZ_{k+j}U^\dagger$, with $j=1,\ldots,n-k$, which act as the identity on every codeword. Similarly, the logical Pauli operators are represented in the code space by
\begin{equation*}
\overline X_i=UX_iU^\dagger,\qquad \overline Z_i=UZ_iU^\dagger,\qquad i=1,\ldots,k .
\end{equation*}
Measuring the stabilizers gives a \emph{syndrome}, which helps identify the error that occurred. In our model the physical errors are resets, which completely erase the information stored in the affected qubits: correcting resets on a known set $E$ is equivalent to correcting arbitrary Pauli errors supported on $E$. This could be formally proven by showing that the two error sets, as well as the standard herasures that replace lost qubits with a maximally mixed state which are also equivalent, satisfy the same Knill--Laflamme error correction conditions~\cite{Knill_2000}.

We focus therefore on Pauli errors supported on $E$. Ignoring phases, we represent an $n$-qubit Pauli string by $\mathbf p=(\mathbf p_X,\mathbf p_Z)\in\mathbb F_2^{2n}$, with $P(\mathbf p)=X^{\mathbf p_X}Z^{\mathbf p_Z}$, and write $\mathbf S_j$, $\overline{\mathbf X}_i$, $\overline{\mathbf Z}_i$ for the vectors associated to $S_j$, $\overline X_i$, $\overline Z_i$. Two Pauli strings anticommute (commute) iff their binary symplectic product
\begin{equation}
[\mathbf p,\mathbf q]=\mathbf p^T\Omega\,\mathbf q,\qquad
\Omega=\begin{pmatrix}0&I_n\\ I_n&0\end{pmatrix},
\end{equation}
equals $1$ ($0$). Now, let $E=\{i_1,\ldots,i_e\}$ be the flagged set of $e=|E|$ erased qubits, and let $P_\alpha$, $\alpha=1,\ldots,2e$, denote the single-qubit Paulis $X_{i_1},\ldots,X_{i_e},Z_{i_1},\ldots,Z_{i_e}$, with associated vectors $\mathbf{p}_\alpha$. An error on $E$ flips the eigenvalue of $S_j$ iff it anticommutes with it. We collect the syndromes of the $P_\alpha$ into the syndrome matrix
\begin{equation}
(A_E)_{j\alpha}=[\mathbf S_j,\mathbf p_\alpha]\in\mathbb F_2,\qquad A_E\in\mathbb F_2^{(n-k)\times2e}.
\end{equation}
A general error on $E$ can be written in vector form as $\sum_{\alpha=1}^{2e}u_\alpha\mathbf p_\alpha$, with coefficients $\mathbf u\in\mathbb F_2^{2e}$. Its syndrome is then $\mathbf s=A_E\mathbf u$.
Similarly, we collect the commutation of the $P_\alpha$ with the logical operators into the logical matrix $B_E\in\mathbb F_2^{2k\times2e}$,
\begin{equation}
(B_E)_{i\alpha}=[\overline{\mathbf Z}_i,\mathbf p_\alpha]\qquad
(B_E)_{k+i,\alpha}=[\overline{\mathbf X}_i,\mathbf p_\alpha] \, .
\end{equation}
with $i=1,\ldots,k$. The vector $B_E\mathbf u$ associated with an error $\sum_\alpha u_\alpha\mathbf p_\alpha$ gives its logical action, with \ $(B_E\mathbf u)_i$ and $(B_E\mathbf u)_{k+i}$ defining the $\overline X_i$ and $\overline Z_i$ components, respectively.

Bob receives the noisy state, the flagged erased set $E$ and the syndrome $\mathbf{s}$ resulting from the stabilizer measurement. To correct the error, the appropriate logical action must be inferred from $\mathbf{s}$, solving
\begin{equation}
A_E\mathbf u=\mathbf s \quad\iff\quad \mathbf u\in\mathbf u_{\mathbf s}+\ker A_E ,
\end{equation}
where $\mathbf u_{\mathbf s}$ is any particular solution and $\ker A_E$ contains the errors invisible to the stabilizers. If all errors compatible with the syndrome share the same logical action $B_E\mathbf u$, the error can be undone with certainty, by finding any $\mathbf u_0$ with $A_E\mathbf u_0=\mathbf s$ (by Gaussian elimination over $\mathbb F_2$) and applying the Pauli $P\big(\sum_\alpha u_{0,\alpha}\mathbf p_\alpha\big)$. The residual error $\mathbf u+\mathbf u_0$ then has zero syndrome and trivial logical action. If instead the compatible errors have different logical actions, the error cannot be undone with certainty. In general, the number of distinct logical actions compatible with a given syndrome is $2^{r_E}$, with
\begin{equation}
r_E=\dim\big[B_E(\ker A_E)\big],
\end{equation}
so that the error can be corrected iff $r_E=0$. If $r_E>0$, Bob cannot determine the logical action with certainty, and we declare failure. This happens precisely when the Knill--Laflamme conditions are violated, which becomes more likely as more qubits are lost: the number $2e$ of error variables grows, while the number $n-k$ of syndrome constraints is fixed. In practical applications, in occasions of failure it is common to apply probabilistic inference approaches to identify the most likely error and apply the corresponding recovery operation. Indeed, a vast portion of the modern decoding literature is dedicated to this problem~\cite{Delfosse_2020, Gullans_2021, DeMarti_2024, Cao_2026}
Our choice of non attempting recovery when $r_E>0$ corresponds to analyzing only the \emph{exact} error correction granted by the Knill--Laflamme conditions, leaving possible developments on approximate error correction~\cite{Knill_2000, Benyi_2010} for future developments.
%


\section{Coherent information, failure probability and entanglement fidelity}
\label{sec: SM observables}

In this section we discuss how to estimate the main observables considered in the main text through stabilizer quantum trajectories. starting from the coherent information.

For a Clifford encoder $U$ and maximally mixed logical input
$\rho_A=\mathbb{1}/2^k$, the coherent information can be expressed as
\begin{equation}
\label{eq: Ic clifford}
I_c(\rho_A,\Lambda_{U})=k - \Ex_E[r_E]\,.
\end{equation}
To prove the expression, we consider first the conditional channel where the set $E$ has been reset. We denote by $|\Psi\rangle$ the noiseless encoded output state, $K=E^{c}$, so that the qubits are partitioned into $R,E,K$, and by $\Psi_X$ the reduced state on a subset $X$. The conditional coherent information is
\begin{equation}
I_c(\rho_A,\Lambda_{U\mid E})=S(\rho_{B|E})-S(\rho_{RB|E})\,,
\end{equation}
where $\rho_{RB|E}=\Psi_{RK}$, $\rho_{B|E}=\Psi_{K}$. Since $|\Psi\rangle$ is pure, $S(\Psi_{RK})=S(\Psi_E)$ and $S(\Psi_K)=S(\Psi_{RE})$. Then
\begin{align*}
I_c(\rho_A,\Lambda_{U\mid E})&=S(\Psi_{RE})-S(\Psi_E)\nonumber\\
&=S(\Psi_R)-\left[S(\Psi_R)+S(\Psi_E)-S(\Psi_{RE})\right]\nonumber\\
&=k-I(R{:}E)_\Psi,
\end{align*}
and the information deficit is exactly the mutual information
between the reference and the erased subsystem.
We now show that, for stabilizer states,
\begin{equation}
    I(R{:}E)_\Psi=r_E\,.
\end{equation}
The state $|\Psi\rangle$ is a stabilizer state, with group $G$ generated by
\begin{equation}\label{eq:generators}
 \{ X^R_i\overline X_i, Z^R_i\overline Z_i \}_{i=1}^k \, \cup \, \{ S_j \}_{j=1}^{n-k}
\end{equation}
where $X^R_i$, $Z^R_i$ act on the $i$-th reference qubit and $S_j = U Z_{k+j}U^\dagger$ for $j=1,\ldots,n-k$. For a stabilizer state $S(Y)=|Y|-\log_2|G_Y|$, with $G_Y$ the elements of its stabilizer group $G$ supported in subsystem $Y$~\cite{Fattal_2004}. Applying this formula to $E$ and $RE$, we find $S(\Psi_{E})=|E|-\log|G_E|$ and $S(\Psi_{RE})=k+|E|-\log|G_{RE}|$;
using $S(\Psi_{R})=k$ (since $R$ is maximally mixed), the terms $k$ and $|E|$ cancel in $I(R{:}E)_\Psi$, giving
\begin{equation}
I(R{:}E)_\Psi=\log\frac{|G_{RE}|}{|G_E|}.
\end{equation}
From Eq.~\eqref{eq:generators}, every element of $G$ has, up to a phase, the form $g=L_R\otimes s\,\overline L$, where $L$ is a $k$-qubit Pauli, $\overline L=U(L\otimes\Id)U^\dagger$ is its encoded version, and $s$ is a product of the $S_j$. In particular, $G_E$ consists of the elements with $L=\Id$ and $s$ supported on $E$. Now let us define
\begin{equation}
\mathcal L_E=\{L:\ L_R\otimes s\,\overline L\in G_{RE}\ \text{for some } s\}.
\end{equation}
The elements of $G_{RE}$ whose part on $R$ is a fixed $L\in\mathcal L_E$ are obtained from any one of them, $g_L$, by multiplication with the elements of $G_E$. Indeed, $g_Lh\in G_{RE}$ for every $h\in G_E$; conversely, if $g\in G_{RE}$ also has $R$-part $L$, then $g_Lg$ acts trivially on $R$, hence $g_Lg\in G_E$. Therefore $|\mathcal{L}_E| = |G_{RE}| / |G_E|$. Finally, we relate $\mathcal{L}_E$ to the decoding matrices. If $L\in\mathcal L_E$, then $s\,\overline L$ is a Pauli supported on $E$, i.e.\ $s\,\overline L=P\big(\sum_\alpha u_\alpha\mathbf p_\alpha\big)$ for some $\mathbf u\in\mathbb F_2^{2e}$. It commutes with all stabilizers, so $A_E\mathbf u=0$, and its logical action is $L$, i.e.\ $B_E\mathbf u$ is the binary vector of $L$. Conversely, for every $\mathbf u\in\ker A_E$, the Pauli $P\big(\sum_\alpha u_\alpha\mathbf p_\alpha\big)$ is supported on $E$ and commutes with all stabilizers. It is therefore a stabilizer times a logical operator, $s\,\overline L$, with $L$ given by $B_E\mathbf u$, so that $L\in\mathcal L_E$. Hence, identifying each $L$ with its binary vector, $\mathcal L_E=B_E(\ker A_E)$ and
\begin{equation}
|\mathcal L_E|=2^{\dim B_E(\ker A_E)}=2^{r_E}.
\end{equation}
We obtain $I(R{:}E)=\log_2|\mathcal L_E|=r_E$, and the unconditional coherent information is
\begin{equation}
I_c(\rho_A,\Lambda_U)=k-\sum_E p(E)\,r_E=k-\Ex_E[r_E]\,.
\end{equation}

Eq.~\eqref{eq: Ic clifford} is the main equation that we employ to estimate $I_c$: unraveling the error channel in $\xi=1,\dots,N_{\rm tr}$ quantum trajectories, each samples the interested qubits $E_\xi$ and $r_{E,\xi}$ is calculated as described in Sec.~\ref{sec: SM decoding}, yielding $I_c(\rho_A,\Lambda_U)=k-1/N_{\rm tr} \sum_\xi{r_{E,\xi}}$.

The failure probability can also be sampled as
\begin{equation}
 \label{eq: Pfail}
    P_{\mathrm{fail}}(U) 
    =\mathbb{E}_E[\mathbf{1}_{r_E>0}]
\end{equation}
where $\mathbf{1}_{r_E>0}$ is $1$ on samples with $r_E>0$ and $0$ otherwise. It is directly related to the information loss, because $r_E\ge\mathbf{1}_{r_E>0}$ implies
\begin{equation}
\label{eq: Pfail upper bound}
    P_{\mathrm{fail}}(U)
    \le \mathbb{E}_E(r_E)
    =k-I_c(\rho_A,\Lambda_U)\,.
\end{equation}
The bound becomes tight at first order in $p$. 
At small reset probability $p$, the leading contribution
comes from patterns containing a single erased qubit,
since patterns with two or more resets have probability
$O(p^2)$. Therefore
\begin{gather}
P_{\mathrm{fail}}(U)=p\sum_{i=1}^n \mathbf{1}_{r_{\{i\}}>0}
+O(p^2),\\
k-I_c(\rho_A,\Lambda_U)=p\sum_{i=1}^n r_{\{i\}}+O(p^2).
\end{gather}
For a single-qubit loss $r_{\{i\}}\le2$. If the lost qubit is one of the $m$ photons generated by sequential emission, actually $r_{\{i\}}\in\{0,1\}$. Each photonic qubit in the circuit representation is initialized in $|0\rangle$, and
the emission CNOT transforms its initial stabilizer
$Z_i$ into $Z_e Z_i$, where $e$ denotes the emitting
qubit. Since the following encoding operations do not act
on the emitted photon, among the final stabilizers, one must
contain $Z_i$ on that photon and $X_i$ and $Y_i$ necessarily anticommute with it and cannot have zero syndrome.
The only possible nontrivial zero-syndrome Pauli
supported on photon $i$ is therefore $Z_i$, implying
$r_{\{i\}}\in\{0,1\}$. Thus, $r_{\{i\}}=\mathbf{1}_{r_{\{i\}}>0}$, making the bound an equality at leading
order in $p$.

The entanglement fidelity
\begin{equation}
    F_{\mathrm e}(U)
    =\langle\Phi_k|
    [\Id_R\otimes(\mathcal D_U\circ\Lambda_U)]
    (|\Phi_k\rangle\langle\Phi_k|)
    |\Phi_k\rangle
\end{equation}
can also be sampled from quantum trajectories.
After decoding and measuring the stabilizer syndrome,
the ancillary qubits are disentangled in a computational
basis state. We denote the resulting pure state of the
logical and reference registers in trajectory $\xi$ by
$|\psi_\xi^{\mathrm{dec}}\rangle_{RL}$.
The entanglement fidelity can then be estimated as
\begin{equation}
    F_{\mathrm e}(U)
    \simeq \frac{1}{N_{\mathrm{tr}}}
    \sum_{\xi=1}^{N_{\mathrm{tr}}}F_{\mathrm e,\xi},
    \qquad
    F_{\mathrm e,\xi}
    =|\langle\Phi_k|\psi_\xi^{\mathrm{dec}}\rangle|^2.
\end{equation}
The overlaps are evaluated by undoing the Bell-pair
preparation with
$U^B_{i,n+i}\equiv
\mathrm H_{n+i}\mathrm{CNOT}_{n+i\to i}$,
which satisfies
$U^B_{i,n+i}|\phi_+\rangle_{i,n+i}=|00\rangle_{i,n+i}$.
Thus,
\begin{equation}
    F_{\mathrm e,\xi}
    =
    |
    \langle 0\cdots0|U^B_{k,n+k}\dots U^B_{1,n+1}
    |\psi_\xi^{\mathrm{dec}}\rangle
    |^2,
\end{equation}
which can be evaluated efficiently in $O(N^3)$
using binary stabilizer algebra.


\section{Details on the statistical mechanical model}
\label{sec: SM statmech}

We start from the decomposition~\eqref{eq:ic} of the coherent information over the erasure patterns $E$, i.e.\ the sets of erased photons:
\begin{equation}
I_c=k-\sum_E p(E)\,\Ex_U\big[I(R{:}E)_\Psi\big],
\end{equation}
where $p(E)=p^{|E|}(1-p)^{n-|E|}$ and $I(R{:}E)_\Psi=k+S(\Psi_E)-S(\Psi_{RE})$. Here $|\Psi\rangle=(\Id_R\otimes U)|\Phi_k\rangle|0\rangle^{n-k}$ is the noiseless encoded state, and $\Psi_Y$ denotes its reduced state on a set $Y$. We further define $K=\{1,\dots,n\}\setminus E$ as the set of kept photons. For a Clifford encoder, $|\Psi\rangle$ is a stabilizer state, and therefore the reduced state $\Psi_Y$ has flat spectrum. In this case, we can replace, with no approximation, the von Neumann entropy with the R\'enyi-2 entropy: $S(\Psi_Y)=-\log_2\Tr\Psi_Y^2$. Replacing further the quenched average over encoders with the annealed one, we arrive at
\begin{equation}
I_c\simeq \sum_E p(E)\,\big(\log_2 \Pur_E-\log_2 \Pur_{RE}\big),
\end{equation}
with $\Pur_Y=\Ex_U\big[\Tr\Psi_Y^2\big]$. The purity $\Tr\Psi_Y^2$ involves two replicas of the state, so each unitary enters through $(U_j\otimes U_j^*)^{\otimes2}$. Averages over random unitaries are conveniently computed for the Haar measure, i.e.\ the uniform distribution over all unitaries. Uniformly random Clifford unitaries form a unitary 3-design~\cite{webb2016cliffordgroupformsunitary,Zhu_2017}: their averages of polynomials of degree up to three in $U$ and $U^*$ coincide with the Haar ones. The second moments needed here can therefore be computed with the Weingarten calculus for Haar unitaries. For $U$ acting on the register, of dimension $\chi$,
\begin{equation}\label{eq:weingarten}
\Ex_U\big[(U\otimes U^*)^{\otimes2}\big]=\sum_{\pi,\sigma\in\{e,s\}}\Wg_{\pi\sigma}(\chi)\,|\pi\rrangle\llangle\sigma|,
\end{equation}
where $|e\rrangle$ and $|s\rrangle$ are the vectorized identity and swap of the two replicas. The Weingarten matrix is the inverse of their Gram matrix $G_{\pi\sigma}(\chi)=\llangle\pi|\sigma\rrangle$, with 
\begin{equation}
G(\chi)=\begin{pmatrix}\chi^2&\chi\\\chi&\chi^2\end{pmatrix},
\end{equation}
and
\begin{equation}
\Wg(\chi)=G(\chi)^{-1}=\frac{1}{\chi^2-1}\begin{pmatrix}1&-1/\chi\\-1/\chi&1\end{pmatrix}.
\end{equation}
Applying Eq.~\eqref{eq:weingarten} to each $U_j$ replaces every unitary by a pair of permutations $\pi_j,\sigma_j\in\{e,s\}$, acting on its input and output legs. Consecutive unitaries are connected through the register: the $\chi/2$ emitter states that are not copied contribute $G_{\pi\sigma}(\chi/2)$, and the emitter copied onto photon $j$ contributes $n^{(\tau_j)}_{\pi\sigma}$, which depends on whether the photon is erased. Summing over the permutations then gives a product of $2\times2$ transfer matrices,
\begin{align}\label{eq:purtransf_new}
\begin{split}
& \Pur_E = v_{E}^{T}\,T_1T_2\cdots T_m\,w, \\ & \Pur_{RE} = v_{RE}^{T}\,T_1T_2\cdots T_m\,w,    
\end{split}
\end{align}
with
\begin{equation*}
T_j=\Wg(\chi)\,\tilde G^{(j)}(\chi)\,\,,\,\,\,\,
\tilde G^{(j)}_{\pi\sigma}(\chi)=G_{\pi\sigma}\!\left(\tfrac{\chi}{2}\right)n^{(\tau_j)}_{\pi\sigma},
\end{equation*}
and
\begin{align}
\begin{split}
& n^{(\tau_j)}_{\pi\sigma}\equiv\llangle \pi,\tau_j|(\mathrm{Copy}\otimes\mathrm{Copy})^{\otimes 2}|\sigma\rrangle, \\ 
& \\
&\tau_j=\begin{cases} s & \text{if } j\in E,\\ e & \text{if } j\notin E.\end{cases}     
\end{split}   
\end{align}
More explicitly 
\begin{equation}
n^{(e)}=\begin{pmatrix}4&2\\2&2\end{pmatrix},
\qquad
n^{(s)}=\begin{pmatrix}2&2\\2&4\end{pmatrix},   
\end{equation}
The boundary vectors are
\begin{equation}\label{eq:boundaries_new}
v_1=\frac{1}{d^2} (d^2,d),\qquad v_2= \frac{1}{d^2}(d,d^2),
\end{equation}
\begin{equation}\label{eq:boundaries_new_1}
w=\Wg(\chi)\left(\prod_{i=m+1}^{n} n^{(i)}_{ee},\ \prod_{i=m+1}^{n} n^{(i)}_{ss}\right),
\end{equation}
where the products in $w$ run over the $k+q$ final photons. At the leading order in $\chi^{-1}=2^{-k-q}$, the transfer matrices can be expanded as
\begin{align}
\begin{split}
& T_j\simeq\frac14\begin{pmatrix}4&2/\chi\\0&2\end{pmatrix}\quad \text{ for  } \, \, j\notin E, \\
\qquad
& T_j\simeq\frac14\begin{pmatrix}2&0\\2/\chi&4\end{pmatrix}\quad \text{ for  } \, \, j\in E.    
\end{split}    
\end{align}
Equations~\eqref{eq:purtransf_new} can be regarded as partition functions of a classical chain of $m+1$ two-state variables, taking the values $e$ and $s$. Let us now consider the term $\Pur_E$. Here, the uniform configuration $e\cdots e$ has a weight $2^{-|E|}$, and it dominates the sum. To see why, consider a configuration with a contiguous region of $s$ instead. Relative to $e\cdots e$, it acquires (i) a factor $2^{\Delta}$, where $\Delta$ is the number of erased qubits in the region minus the number of kept ones (each erased qubit gains a factor $2$, each kept one loses a factor $2$); (ii) a factor of order $1/\chi=2^{-(k+q)}$ for each domain wall, namely $1/\chi$ for a wall from $s$ to $e$ and $1/(2\chi)$ for one from $e$ to $s$; (iii) a factor $1/d=2^{-k}$ if the region touches the left boundary, since the traced-out reference favors $e$. Such a configuration is therefore relevant only if $\Delta$ is of order $k+q$. This is exponentially unlikely for $p<1/2$: along the chain, the excess of erased over kept qubits performs a random walk that drifts downwards, and it exceeds $\Delta$ above any starting point with probability $[p/(1-p)]^{\Delta}$. With $\Delta\simeq k+q$, these corrections are exponentially small in $k+q$. \\

For $\Pur_{RE}$ the reference is part of the region, and it now favors $s$ at the left boundary. In the uniform configuration $e\cdots e$ the reference is mismatched, which costs a factor $1/d=2^{-k}$, and each erased qubit costs a factor $1/2$, as before. Its weight is therefore $2^{-k-|E|}$. Consider now a region of $s$ starting at the left boundary and covering the first $j-1$ qubits. Since a wall from $s$ to $e$ is possible only at an erased qubit, the region must end at an erased qubit $j$. Relative to $e\cdots e$, this configuration acquires (i) a factor $d=2^{k}$, because the reference is now matched; (ii) a factor $2^{\Delta_{j-1}}$, where
\begin{equation}
    \Delta_j = | \{ 1, \dots, j \} \cap E | - | \{ 1, \dots, j \} \cap K |
\end{equation}
is the number of erased minus kept qubits among the first $j$; (iii) a factor $1/\chi=2^{-(k+q)}$ for its single wall. This gives a total factor $2^{\Delta_{j-1}-q}=2^{\Delta_j-q-1}$, i.e.\ the term is suppressed only by $\propto 2^{-q}$. These configurations must be kept for every erased qubit $j\le m$. Similarly, the fully $s$ configuration has no wall and acquires $d\,2^{\Delta_n}=2^{k+\Delta_n}$. All other configurations (regions of $s$ away from the left boundary, or several regions) are suppressed as for $\Pur_E$. Hence
\begin{equation}
\Pur_{RE}\simeq 2^{-k-|E|}\Big[1+\sum_{j\in E,\,j\le m}2^{\Delta_j-q-1}+2^{k+\Delta_n}\Big],
\end{equation}
and, together with $\Pur_E\simeq2^{-|E|}$,
\begin{equation}\label{eq:Icfinale}
I_c\simeq k-\sum_E p(E)\,\log_2\Big[1+\sum_{j\in E,\,j\le m}2^{\Delta_j-q-1}+2^{k+\Delta_n}\Big].
\end{equation}
In practice, this expression can be evaluated by sampling erasure patterns $E$. $\Delta_j$ can be seen as a random walk of $n$ independent steps $\pm 1$, with probabilities $p$ and $1-p$; each step averages to $p (+1) + (1-p) (-1) = 2p -1$. This yields
\begin{equation}
k+\Delta_n=n\big[r-(1-2p)\big]+O(\sqrt n) \, .
\end{equation}
Thus, if $p<p_c$ with $p_c=(1-r)/2$, the last term in Eq.\eqref{eq:Icfinale} goes to zero exponentially fast in $n$, and only the domain corrections remain, so that $I_c/k$ is close to $1$. If $p>p_c$, the last term dominates, so that $I_c\simeq-\Delta_n\simeq n(1-2p)$, i.e.\ $I_c/k\simeq(1-2p)/r<1$; the cap at $2k$ gives $I_c/k=-1$ for larger $p$. The transition $p_c=(1-r)/2$ corresponds to the capacity of the erasure channel. It results from the competition between the two uniform configurations, $e\cdots e$ (the term $1$) and $s\cdots s$ (the term $2^{k+\Delta_n}$). \\

For $p<p_c$ the deficit in the coherent information is
\begin{equation}
1-\frac{I_c}{k}\simeq\frac1k\,\Ex_E\log_2\!\big[1+2^{-q}Z\big],\qquad Z=\sum_{j\in E,\,j\le m}2^{\Delta_j-1}.
\end{equation}
Since the walk $\Delta_j$ drifts downwards for $p<1/2$, $Z$ is typically of order one: the deficit is $O(1/k)$ and decreases exponentially with $q$. \\

For $p<1/3$ the deficit can be bounded easily. Since $\log_2(1+x)\le x/\ln2$, we have $\Ex_E\log_2\!\big[1+2^{-q}Z\big]\le 2^{-q}\,\Ex_E[Z]/\ln2$, a bound that is tight when $2^{-q} Z\ll1$. Writing $\Delta_{j-1}$ as a sum of independent steps $\pm1$, gives $\Ex[2^{\Delta_{j-1}}]=x^{j-1}$ with $x=2p+(1-p)/2=(1+3p)/2$. We find therefore
\begin{equation}
\Ex[Z]=p\sum_{j=1}^{m}x^{j-1}=\frac{2p}{1-3p} (1-x^{m}),
\end{equation}
and
\begin{equation}
1-\frac{I_c}{k}\lesssim\frac{2^{-q}}{k\ln2}\,\frac{2p}{1-3p} \big[1-\big(\frac{1+3p}{2}\big)^{m}\big].
\end{equation}
For $p<1/3$, $x<1$ and the right hand side goes to $2^{-q}\,2p/[(1-3p)\,k\ln2]$ for large $m$. The bound is tight when the walks dominating $\Ex_E[Z]$ satisfy $2^{-q} Z \ll1$. Since $Z\sim 2^{\Delta_{\max}}$ this requires $\big(2p/(1-p)\big)^{q}\ll1$, i.e.\ small $p$ or large $q$, and not too close to $p=1/3$. For $p>1/3$, instead, $x>1$ and the bound grows like $x^m$ becoming useless.

\end{document}